\documentclass[12pt,a4paper]{article}

\usepackage[utf8]{inputenc}
\usepackage[T1]{fontenc}
\usepackage[english]{babel}
\usepackage{lmodern}

\usepackage{amsmath,amssymb,amsfonts,amsthm}
\usepackage{graphicx}
\usepackage{wrapfig}
\usepackage{float}
\usepackage{cite}

\usepackage[margin=2.5cm]{geometry}
\usepackage{xcolor}

\usepackage[
    colorlinks=true,
    linkcolor=blue,
    citecolor=blue,
    urlcolor=blue
]{hyperref}

\newtheorem{theorem}{Theorem}
\newtheorem{lemma}{Lemma}

\title{\Large\bfseries
Localization of a Radial Stress Extremum\\
in a Hereditary Model with a Moving Boundary}

\author{
Andrii V. Siasiev and Roman O. Bilichenko\\[4pt]
\small Department of Mathematical Analysis and Optimization\\
\small Oles Honchar Dnipro National University, Ukraine\\[3pt]
\small \texttt{syasevandr@gmail.com},
\texttt{roman.bilichenko@ukr.net}\\[3pt]
\small ORCID:
\href{https://orcid.org/0000-0002-0654-7360}
{0000-0002-0654-7360},
\href{https://orcid.org/0000-0001-5940-6716}
{0000-0001-5940-6716}
}

\date{\small December 2026}

\begin{document}

\maketitle

\begin{abstract}
The problem of localization of the global minimum of radial stress in a viscoelastic hollow cylinder undergoing internal surface accretion is investigated. The mechanical formulation accounts for material aging, hereditary effects, and decreasing internal pressure. Within a linear hereditary model with a moving boundary, the governing Volterra integral equation is reduced to an equivalent second-order ordinary differential equation. The initial conditions accounting for instantaneous initial loading are established, and the existence and uniqueness of the solution are justified. An analytical sufficient condition for the localization of the unique global minimum of radial stress at the interface between the original and accreted materials is proved. The corresponding critical accretion duration depends only on the rheological parameters and is independent of the geometrical dimensions of the cylinder and the initial pressure. Under this condition, the maximum radial compression strictly exceeds the applied internal pressure throughout the accretion process. The influence of finite-duration preloading on the initial hereditary state is investigated. Sharp two-sided bounds on the critical accretion duration are established over the class of absolutely continuous monotone preloading histories. Explicit estimates accounting for the material age and preloading duration are derived. The instantaneous loading criterion is recovered through a limiting transition that is uniform over the admissible preloading histories with zero initial material age. Numerical calculations illustrate three spatial localization regimes of the radial stress minimum: at the material interface, within the accreted material, and at the inner surface. The results enable the identification of regimes of interface localization without reconstructing the entire spatial stress field.
\end{abstract}


\medskip


\medskip
    \section{Introduction}

Mathematical modelling of technological processes
involving successive material attachment to the surface
of a deformable body leads to a class of continuum
mechanics problems in time-dependent domains.
Such processes arise in additive manufacturing,
the deposition of coatings, the restoration of machine
parts by build-up methods, and the formation of solids
through material solidification.

A distinctive feature of surface accretion is that
the stress-strain state depends on both the applied
loads and the conditions under which individual
material layers are incorporated into the body.
In the presence of hereditary effects and material
aging, this dependence becomes more complicated
because different material particles enter the
deformation process at different times.

The determination of the magnitude and spatial
location of stress extrema is particularly important
in this context. During the internal accretion of
a hollow cylinder, radial compressive stresses
within the cylinder wall may exceed the applied
internal pressure in absolute value. Establishing
the conditions under which such regimes occur
requires a qualitative analysis of the governing
mechanical and mathematical models.

The foundations of the mechanics of growing bodies
were established in the classical study of Brown
and Goodman~\cite{BrownGoodman1963}.
Systematic treatments of growing viscoelastic
bodies and hereditary constitutive relations
are presented in~\cite{ArutyunyanDrozdovNaumov1987,
Drozdov1998}, while the principal developments
in the mechanics of growing deformable solids
are summarized in the review by Naumov~\cite{Naumov1994}.

Modern approaches to surface growth employ
geometric descriptions, nonlinear constitutive
relations, and evolving reference configurations.
Sozio and Yavari~\cite{SozioYavari2017} formulated
initial-boundary value problems for growing
cylindrical and spherical elastic bodies.
Their geometric framework incorporates loading
and deformation histories into the material metric.
The formation of residual stresses associated
with incompatible surface growth is investigated
in~\cite{ZurloTruskinovsky2017,TruskinovskyZurlo2019}.

The stability of surface accretion in prestretched
elastic bodies was investigated by Abeyaratne
et al.~\cite{Abeyaratne2022}.
The influence of the mechanical properties of
the surrounding medium on growth stability was
subsequently addressed in~\cite{Abeyaratne2023}.
These investigations demonstrate the importance
of attachment conditions and mechanical constraints
in determining the behaviour of growing solids.

Pradhan and Yavari~\cite{PradhanYavari2023}
developed a geometric nonlinear theory incorporating
both material accretion and ablation.
A discrete description of layered growth was
proposed by Renzi et al.~\cite{Renzi2024}.
In~\cite{PradhanYavari2024}, a coupled finite-strain
thermoelastic formulation was developed for
phase-change-induced accretion, with the motion
of the boundary determined as part of the solution.

An important extension of surface growth mechanics
to inelastic constitutive behaviour was recently
presented by Nevenchannyy et al.~\cite{Nevenchannyy2026}.
Their investigation of accreting viscoplastic
bodies demonstrates the influence of material
addition rates on stress relaxation.
This observation motivates further investigation
of the relationship between accretion duration
and stress evolution in rate-dependent materials.

The present study addresses a different constitutive
setting, namely the internal accretion of an aging
linear viscoelastic cylinder with a prescribed
moving boundary. The hereditary constitutive law
explicitly accounts for the attachment times of
individual material layers and the loading history
of the original body.

Volterra integral equations provide a natural
mathematical framework for describing hereditary
processes. General results concerning their
solvability, uniqueness, and transformation
are presented in~\cite{Brunner2017,Gripenberg1990}.
However, the solvability of a governing hereditary
equation does not by itself determine the spatial
location of stress extrema. This requires additional
qualitative information about the solution and
its dependence on the model parameters.

The investigations~\cite{SiasievBinkevich1999,
SiasievShcherbyna2009,Siasiev2022,SiasievBilichenko2024}
constitute the immediate background of the present
study of internally accreting cylindrical bodies.

In~\cite[Section~5.4, formulas (35)--(45)]{Siasiev2022},
a governing hereditary integral equation was
derived, its reduction to an ordinary differential
equation was performed, and a solution in quadratures
was obtained. Numerical calculations were used
to investigate the influence of accretion duration
on the stress-strain state of the cylinder.
In the present investigation, particular attention
is paid to the initial condition of the reduced
differential equation and the contribution of
instantaneous initial loading to the subsequent
hereditary response.

In~\cite{SiasievBilichenko2024}, regression analysis
was employed to describe relationships between
stresses in individual layers of an accreting
cylinder. The resulting approximations characterize
relationships between tangential stresses but
are not intended to determine analytically the
spatial location of the global minimum of radial
normal stress.

These considerations motivate the problem of
establishing analytical conditions under which
the global minimum of radial stress is attained
at the interface between the original and accreted
materials. A related mathematical problem is
to determine how such conditions depend on the
loading history of the original cylinder without
prescribing a particular preloading pressure function.

The aim of this paper is to establish analytical
conditions for the localization of the global
minimum of radial stress in a hereditary model
with a moving boundary and to derive bounds on
the critical accretion duration accounting for
the loading history.

To achieve this aim, the following problems
are addressed:
\begin{itemize}
    \item establishing the equivalence between
    the hereditary integral formulation and
    the corresponding Cauchy problem, including
    the contribution of initial loading;
    \item deriving an analytical sufficient
    condition for the localization of the unique
    global minimum of radial stress;
    \item establishing sharp two-sided bounds
    on the critical accretion duration for a class
    of absolutely continuous monotone preloading
    histories;
    \item numerically investigating the influence
    of accretion duration on the magnitude and
    spatial location of the radial stress minimum.
\end{itemize}

The main mathematical contribution of the paper
consists in deriving an analytical sufficient
condition for the localization of the radial
stress minimum and establishing sharp bounds
on the critical accretion duration for the
prescribed class of loading histories.
In contrast to the numerical and regression-based
approaches employed in~\cite{Siasiev2022,
SiasievBilichenko2024}, the proposed method relies
on a qualitative analysis of the solution of
the governing hereditary problem.

The practical significance of the results lies
in the possibility of identifying regimes of
internal radial compressive stress concentration
directly from the model parameters, without
reconstructing the entire spatial and temporal
stress field.

	\section{Mathematical formulation of the problem}

Consider a hollow circular cylinder made of an aging linear
viscoelastic material with initial inner radius $a_0$ and
outer radius $b_0$. Starting at time $t=0$, the cylinder
is subjected to internal pressure $P(t)$ and undergoes
continuous inward surface accretion of a material with
the same rheological properties. The duration of the
accretion process is denoted by $T>0$.

Following the mechanical formulation presented
in~\cite[Section~5.4]{Siasiev2022}, we consider
axisymmetric quasi-static deformation under the assumptions
of infinitesimal strains, material incompressibility,
and plane strain. Perfect bonding between the original
and accreted materials is assumed. At the instant of
attachment of each elementary layer, the deviatoric
part of its stress tensor is zero.

The variation of the inner radius of the cylinder due
to material accretion is prescribed by
\begin{equation}
    \frac{1}{a^2(t)}
    =\frac{1}{a_0^2}+\frac{D}{T}t,
    \qquad 0\leq t\leq T,
    \label{eq:growth}
\end{equation}
where
\begin{equation}
    D=\frac{1}{a_1^2}-\frac{1}{a_0^2},
    \qquad 0<a_1<a_0<b_0,
    \label{eq:geometry}
\end{equation}
and $a_1=a(T)$ is the inner radius of the cylinder
at the end of the accretion process.

Introduce the domains occupied by the original and
accreted materials:
\begin{equation}
    \begin{aligned}
        \Omega_0&=\{r:a_0\leq r\leq b_0\},\\
        \Omega_1(t)&=\{r:a(t)\leq r<a_0\}.
    \end{aligned}
    \label{eq:domains}
\end{equation}

\begin{figure}[htbp]
    \centering
    \includegraphics[width=0.7\textwidth]{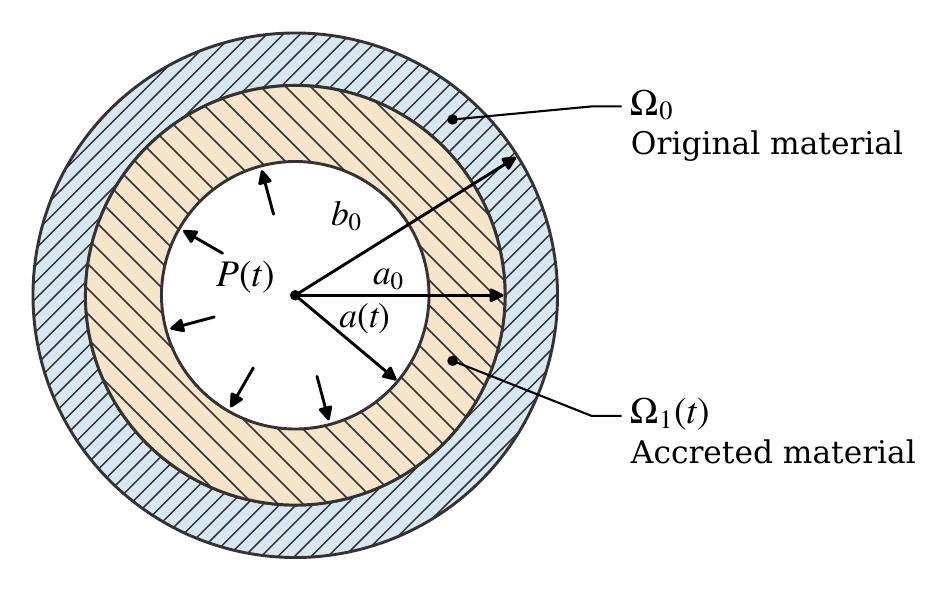}
    \caption{Geometry of the hollow cylinder undergoing
    internal surface accretion.}
    \label{fig:cylinder}
\end{figure}

The geometry of the cylinder and the domains occupied
by the original and accreted materials are shown
in Fig.~\ref{fig:cylinder}.

The attachment time of an elementary layer of radius
$r$, determined by the condition $a(s)=r$, follows
from~\eqref{eq:growth}:
\begin{equation}
    s(r)=\frac{T}{D}
    \left(\frac{1}{r^2}-\frac{1}{a_0^2}\right),
    \qquad r\in\Omega_1(t).
    \label{eq:attachment}
\end{equation}

The equilibrium equation in cylindrical coordinates,
in the absence of body forces, takes the form
\begin{equation}
    \frac{\partial\sigma_r}{\partial r}
    +\frac{\sigma_r-\sigma_\theta}{r}=0,
    \label{eq:equilibrium}
\end{equation}
where $\sigma_r$ and $\sigma_\theta$ denote the radial
and circumferential normal stresses, respectively.

The boundary conditions are given by
\begin{equation}
    \sigma_r(t,a(t))=-P(t),
    \qquad
    \sigma_r(t,b_0)=0.
    \label{eq:boundary}
\end{equation}

At the interface between the original and accreted
materials, the radial stress satisfies the continuity
condition
\begin{equation}
    \sigma_r(t,a_0-0)=\sigma_r(t,a_0+0),
    \qquad 0<t\leq T.
    \label{eq:continuity}
\end{equation}

The relaxation function of the material is taken
in the form
\begin{equation}
    \mu(t,\tau)=2G
    \left[1-c(\tau)
    \left(1-e^{-\gamma(t-\tau)}\right)\right],
    \label{eq:relaxation}
\end{equation}
where
\begin{equation}
    c(\tau)=C_0+A_0e^{-\beta\tau}.
    \label{eq:aging}
\end{equation}

The material parameters are assumed to satisfy
the conditions
\begin{equation}
    \begin{gathered}
        G>0,\qquad \beta>0,\qquad \gamma>0,\\
        C_0\geq0,\qquad A_0\geq0,\qquad
        0<C_0+A_0<1.
    \end{gathered}
    \label{eq:parameters}
\end{equation}
Here $G$ is the constant instantaneous shear modulus;
$C_0$ and $A_0$ are dimensionless rheological parameters;
$\beta$ and $\gamma$ characterize material aging and
stress relaxation, respectively.

Conditions~\eqref{eq:parameters} imply the following
uniform bounds on the relaxation function:
\begin{equation}
    0<2G(1-C_0-A_0)\leq\mu(t,\tau)\leq2G,
    \qquad 0\leq\tau\leq t.
    \label{eq:kernelbounds}
\end{equation}

During the accretion process, the internal pressure
varies according to the law
\begin{equation}
    P(t)=P_0\left(1-\frac{t}{2T}\right),
    \qquad P_0>0.
    \label{eq:pressure}
\end{equation}

We first consider instantaneous application of the
initial pressure $P_0$ to an initially undeformed
cylinder. The age of the original material at the
onset of loading is assumed to be zero. The case
of a finite preloading history will be considered
separately.
	
	%%% ----------------------------------------------------------------------
	
\section{Governing integral equation}

Let $w_r(t,r)$ denote the radial material velocity.
Under the assumptions of axisymmetry, incompressibility,
and plane strain, the continuity equation takes the form
\[
    \frac{\partial w_r}{\partial r}
    +\frac{w_r}{r}=0.
\]

Integrating this equation with respect to $r$, we obtain
\[
    w_r(t,r)=\frac{v(t)}{r}.
\]

Perfect bonding between the original and accreted
materials implies continuity of the radial material
velocity at their interface. Consequently, the function
$v(t)$ is common to both material domains.

The nonzero components of the rate-of-deformation
tensor are therefore given by
\[
    d_{rr}(t,r)
    =\frac{\partial w_r}{\partial r}
    =-\frac{v(t)}{r^2},
    \qquad
    d_{\theta\theta}(t,r)
    =\frac{w_r}{r}
    =\frac{v(t)}{r^2}.
\]

Within the infinitesimal-strain approximation,
the change in the radial coordinate of a material
particle is neglected when evaluating the
first-order strain increments. The strain history
of each material layer is thus obtained by temporal
integration of the corresponding strain rates,
starting from its own reference configuration.

Introduce a function $A(t)$ such that $A'(t)=v(t)$,
where $A(0)$ accounts for the instantaneous initial
deformation of the original cylinder.

Integrating the radial material velocity and
including the initial displacement, we obtain
for the original material
\begin{equation}
    u_r(t,r)=\frac{A(t)}{r},
    \qquad r\in\Omega_0.
    \label{eq:displacement_original}
\end{equation}

For a material layer attached at time $s(r)$,
the radial displacement relative to its attachment
configuration is given by
\begin{equation}
    u_r(t,r)=\frac{A(t)-A(s(r))}{r},
    \qquad r\in\Omega_1(t).
    \label{eq:displacement_accreted}
\end{equation}

For convenience, introduce the notation
\begin{equation}
    v(t)=A'(t),\qquad
    k_0=\frac{1}{a_0^2}-\frac{1}{b_0^2}.
    \label{eq:notation}
\end{equation}

For the original material, integration of the
strain rates, including the instantaneous initial
strain, yields
\[
    -\varepsilon_r(t,r)
    =\varepsilon_\theta(t,r)
    =\frac{A(t)}{r^2},
    \qquad r\in\Omega_0.
\]

For the accreted material, the strain increments
are integrated from the instant of attachment,
with zero initial strain relative to the
attachment configuration:
\[
    \begin{aligned}
        -\varepsilon_r(t,r)
        &=\varepsilon_\theta(t,r)\\
        &=\frac{1}{r^2}
        \int_{s(r)}^t v(\tau)\,d\tau\\
        &=\frac{A(t)-A(s(r))}{r^2},
        \qquad r\in\Omega_1(t).
    \end{aligned}
\]

In both material domains, $\varepsilon_z=0$.

The resulting displacement and strain
representations are consistent with the
layer-dependent formulation adopted
in~\cite[Section~5.4]{Siasiev2022}.
In particular, the strain history of the
accreted material is determined by integrating
the local strain rates rather than by spatial
differentiation of a displacement field
defined relative to different attachment
configurations.

To account for instantaneous initial loading,
we introduce the hereditary function of the
original material:
\begin{equation}
    H(t)=A(0)\mu(t,0)
    +\int_0^t\mu(t,\tau)v(\tau)\,d\tau.
    \label{eq:H}
\end{equation}

The first term in~\eqref{eq:H} represents the
hereditary contribution of the initial deformation.
For an elementary layer attached at time $s$,
the corresponding hereditary function is
\begin{equation}
    B(t,s)=
    \int_s^t\mu(t-s,\tau-s)v(\tau)\,d\tau,
    \qquad 0\leq s\leq t.
    \label{eq:B}
\end{equation}

Under the adopted assumptions, the difference
between the circumferential and radial normal
stresses is determined by
\begin{equation}
    \sigma_\theta-\sigma_r=
    \begin{cases}
        \displaystyle\frac{2H(t)}{r^2},
        & r\in\Omega_0,\\[6pt]
        \displaystyle\frac{2B(t,s(r))}{r^2},
        & r\in\Omega_1(t).
    \end{cases}
    \label{eq:stress_difference}
\end{equation}

For the axial normal stress, we have
\begin{equation}
    \sigma_z=\frac{\sigma_r+\sigma_\theta}{2}.
    \label{eq:axial_stress}
\end{equation}

Since $B(t,t)=0$ by~\eqref{eq:B},
relations~\eqref{eq:boundary},
\eqref{eq:stress_difference}, and
\eqref{eq:axial_stress} imply that the stress state
of a material layer at the instant of attachment
satisfies
\begin{equation}
    \sigma_r(t,a(t))
    =\sigma_\theta(t,a(t))
    =\sigma_z(t,a(t))
    =-P(t),\qquad t>0.
    \label{eq:hydrostatic}
\end{equation}

Thus, the newly attached material is in a state
of hydrostatic compression.

Integrating the equilibrium equation
\eqref{eq:equilibrium} with due account of
\eqref{eq:stress_difference} and the boundary
conditions~\eqref{eq:boundary}, we obtain
the following representation of the radial
stress in the original material:
\begin{equation}
    \sigma_r(t,r)=H(t)
    \left(\frac{1}{b_0^2}-\frac{1}{r^2}\right),
    \qquad r\in\Omega_0.
    \label{eq:stress_original}
\end{equation}

In the accreted material, the corresponding
representation is
\begin{equation}
    \sigma_r(t,r)=-P(t)
    +2\int_{a(t)}^r
    \frac{B(t,s(\rho))}{\rho^3}\,d\rho,
    \qquad r\in\Omega_1(t).
    \label{eq:stress_accreted}
\end{equation}

The continuity condition~\eqref{eq:continuity},
together with~\eqref{eq:stress_original}
and~\eqref{eq:stress_accreted}, yields
\begin{equation}
    P(t)=k_0H(t)
    +2\int_{a(t)}^{a_0}
    \frac{B(t,s(\rho))}{\rho^3}\,d\rho.
    \label{eq:pressure_balance}
\end{equation}

According to~\eqref{eq:attachment},
\begin{equation}
    \frac{2\,d\rho}{\rho^3}
    =-\frac{D}{T}\,ds.
    \label{eq:change_variable}
\end{equation}

Changing the integration variable
in~\eqref{eq:pressure_balance}
using~\eqref{eq:change_variable}, we obtain
\begin{equation}
    P(t)=k_0H(t)
    +\frac{D}{T}\int_0^t B(t,s)\,ds.
    \label{eq:pressure_time}
\end{equation}

Substituting expressions~\eqref{eq:H}
and~\eqref{eq:B} into~\eqref{eq:pressure_time}
and changing the order of integration,
we arrive at the governing hereditary
integral equation
\begin{equation}
    P(t)=A(0)\mu_1(t,0)
    +\int_0^t\mu_1(t,\tau)v(\tau)\,d\tau,
    \label{eq:volterra}
\end{equation}
where
\begin{equation}
    \mu_1(t,\tau)=k_0\mu(t,\tau)
    +\frac{D}{T}
    \int_0^\tau\mu(t-s,\tau-s)\,ds.
    \label{eq:effective_kernel}
\end{equation}

Substituting the relaxation function
\eqref{eq:relaxation} into
\eqref{eq:effective_kernel}, we represent
the integral kernel in the form
\begin{equation}
    \mu_1(t,\tau)=g(\tau)
    -p(\tau)\left(1-e^{-\gamma(t-\tau)}\right),
    \label{eq:kernel_representation}
\end{equation}
where
\begin{equation}
    g(t)=2G\left(k_0+\frac{D}{T}t\right)
    \label{eq:g}
\end{equation}
and
\begin{equation}
    \begin{aligned}
        p(t)=2G\bigg[
        &k_0(C_0+A_0e^{-\beta t})\\
        &+\frac{D}{T}
        \left(C_0t+
        \frac{A_0}{\beta}(1-e^{-\beta t})\right)
        \bigg].
    \end{aligned}
    \label{eq:p}
\end{equation}

By virtue of conditions~\eqref{eq:geometry},
\eqref{eq:parameters}, and definition
\eqref{eq:notation}, the functions
\eqref{eq:g} and~\eqref{eq:p} satisfy
\begin{equation}
    g(t)>0,\qquad 0<p(t)<g(t),
    \qquad t\in[0,T].
    \label{eq:gp_bounds}
\end{equation}

Setting $t=0$ in~\eqref{eq:volterra}
and using~\eqref{eq:kernel_representation},
we obtain the initial value of the function $A(t)$:
\begin{equation}
    A(0)=\frac{P_0}{g(0)}.
    \label{eq:initial_A}
\end{equation}

Equation~\eqref{eq:volterra}, together with
\eqref{eq:kernel_representation} and
\eqref{eq:initial_A}, provides the basis for
the subsequent differential reduction and
qualitative analysis of the hereditary problem.
	%%% ----------------------------------------------------------------------
\section{Differential reduction of the hereditary equation}

The particular structure of the kernel
\eqref{eq:kernel_representation} makes it possible
to reduce the hereditary integral equation
\eqref{eq:volterra} to an ordinary differential
equation.

A differential reduction of the corresponding
hereditary model was considered
in~\cite[Section~5.4, formulas (38)--(44)]{Siasiev2022}.
In the present formulation, the initial condition
is specified by explicitly accounting for the
hereditary contribution of instantaneous initial
loading.

\begin{lemma}
Under conditions~\eqref{eq:geometry}
and~\eqref{eq:parameters}, let
$P\in C^2[0,T]$, $P(0)=P_0$.
Then the integral equation~\eqref{eq:volterra}
with the kernel~\eqref{eq:kernel_representation}
in the class $A\in C^1[0,T]$ is equivalent
to the differential equation
\begin{equation}
    \begin{aligned}
        g(t)A''(t)
        &+\big[g'(t)+\gamma g(t)
        -\gamma p(t)\big]A'(t)\\
        &=P''(t)+\gamma P'(t)
    \end{aligned}
    \label{eq:reduced_ode}
\end{equation}
with the initial conditions
\begin{equation}
    \begin{aligned}
        A(0)&=\frac{P_0}{g(0)},\\[4pt]
        A'(0+)&=
        \frac{P'(0+)+\gamma p(0)A(0)}{g(0)}.
    \end{aligned}
    \label{eq:cauchy_conditions}
\end{equation}
in the class $A\in C^2[0,T]$.
\end{lemma}

\begin{proof}
Let $A\in C^1[0,T]$ satisfy the integral
equation~\eqref{eq:volterra}.
Introduce the auxiliary hereditary function
\begin{equation}
    \begin{aligned}
        M(t)={}&p(0)A(0)e^{-\gamma t}\\
        &+\int_0^t p(\tau)e^{-\gamma(t-\tau)}
        A'(\tau)\,d\tau.
    \end{aligned}
    \label{eq:M}
\end{equation}

Differentiating the integral equation
\eqref{eq:volterra} with due account of the kernel
representation~\eqref{eq:kernel_representation},
we obtain
\begin{equation}
    P'(t)=g(t)A'(t)-\gamma M(t).
    \label{eq:pressure_derivative}
\end{equation}

It follows directly from~\eqref{eq:M} that
$M\in C^1[0,T]$ and
\begin{equation}
    M'(t)=p(t)A'(t)-\gamma M(t).
    \label{eq:M_derivative}
\end{equation}

Since $P\in C^2[0,T]$, $g\in C^1[0,T]$,
and $g(t)>0$ by~\eqref{eq:gp_bounds},
relation~\eqref{eq:pressure_derivative} implies
\[
    A'(t)=\frac{P'(t)+\gamma M(t)}{g(t)}
    \in C^1[0,T].
\]
Consequently, $A\in C^2[0,T]$.

Differentiating~\eqref{eq:pressure_derivative}
and using~\eqref{eq:M_derivative}, we arrive at
\begin{equation}
    \begin{aligned}
        P''(t)={}&g'(t)A'(t)+g(t)A''(t)\\
        &-\gamma p(t)A'(t)+\gamma^2M(t).
    \end{aligned}
    \label{eq:second_derivative}
\end{equation}

Eliminating the function $M(t)$ from
relations~\eqref{eq:pressure_derivative}
and~\eqref{eq:second_derivative}, we obtain
the differential equation~\eqref{eq:reduced_ode}.

Setting $t=0$ in~\eqref{eq:M} yields
\begin{equation}
    M(0)=p(0)A(0).
    \label{eq:M_initial}
\end{equation}

Substituting~\eqref{eq:M_initial}
into~\eqref{eq:pressure_derivative} at $t=0+$
and taking into account~\eqref{eq:initial_A},
we obtain the initial conditions
\eqref{eq:cauchy_conditions}.

We now prove the converse statement.
Let $A\in C^2[0,T]$ be a solution of the
Cauchy problem~\eqref{eq:reduced_ode},
\eqref{eq:cauchy_conditions}.
Introduce the residual of the integral
equation~\eqref{eq:volterra}:
\begin{equation}
    \begin{aligned}
        F(t)={}&A(0)\mu_1(t,0)\\
        &+\int_0^t\mu_1(t,\tau)A'(\tau)\,d\tau
        -P(t).
    \end{aligned}
    \label{eq:residual}
\end{equation}

Differentiating~\eqref{eq:residual} and using
\eqref{eq:kernel_representation} and~\eqref{eq:M},
we obtain
\begin{equation}
    F'(t)=g(t)A'(t)-\gamma M(t)-P'(t).
    \label{eq:residual_derivative}
\end{equation}

By virtue of~\eqref{eq:reduced_ode},
\eqref{eq:M_derivative},
and~\eqref{eq:residual_derivative},
the residual satisfies the differential equation
\begin{equation}
    F''(t)+\gamma F'(t)=0.
    \label{eq:residual_ode}
\end{equation}

The initial conditions~\eqref{eq:cauchy_conditions}
and relation~\eqref{eq:M_initial} imply that
\begin{equation}
    F(0)=0,\qquad F'(0+)=0.
    \label{eq:residual_initial}
\end{equation}

The unique solution of the Cauchy problem
\eqref{eq:residual_ode},
\eqref{eq:residual_initial}
is $F(t)\equiv0$. Consequently, the integral
equation~\eqref{eq:volterra} is satisfied.
\end{proof}

Since $g(t)>0$ on $[0,T]$ by
\eqref{eq:gp_bounds}, and all coefficients
of~\eqref{eq:reduced_ode} are continuous,
the Cauchy problem
\eqref{eq:reduced_ode},
\eqref{eq:cauchy_conditions}
has a unique solution on the entire interval
$[0,T]$.

For the subsequent qualitative analysis,
we rewrite~\eqref{eq:reduced_ode} as a
first-order differential equation with respect
to the function $v(t)=A'(t)$:
\begin{equation}
    v'(t)+q(t)v(t)
    =\frac{P''(t)+\gamma P'(t)}{g(t)},
    \label{eq:v_general}
\end{equation}
where
\begin{equation}
    q(t)=\frac{g'(t)}{g(t)}
    +\gamma\left(1-\frac{p(t)}{g(t)}\right).
    \label{eq:q}
\end{equation}

It follows from~\eqref{eq:g}
and~\eqref{eq:gp_bounds} that $q(t)>0$
for all $t\in[0,T]$.

For the prescribed pressure law
\eqref{eq:pressure}, equation~\eqref{eq:v_general}
takes the form
\begin{equation}
    v'(t)+q(t)v(t)
    =-\frac{\gamma P_0}{2Tg(t)}.
    \label{eq:v_ode}
\end{equation}

From definitions~\eqref{eq:g} and~\eqref{eq:p},
we have
\begin{equation}
    \frac{p(0)}{g(0)}=C_0+A_0.
    \label{eq:initial_ratio}
\end{equation}

Therefore, the second initial condition
in~\eqref{eq:cauchy_conditions},
together with~\eqref{eq:pressure}
and~\eqref{eq:initial_ratio}, yields
\begin{equation}
    v(0+)=\frac{P_0}{g(0)}
    \left[\gamma(C_0+A_0)-\frac{1}{2T}\right].
    \label{eq:v_initial}
\end{equation}

Introduce the critical accretion duration
\begin{equation}
    T_{\mathrm{cr}}
    =\frac{1}{2\gamma(C_0+A_0)}.
    \label{eq:Tcritical}
\end{equation}

Relations~\eqref{eq:v_initial}
and~\eqref{eq:Tcritical} immediately imply
\begin{equation}
    \operatorname{sgn}v(0+)
    =\operatorname{sgn}(T-T_{\mathrm{cr}}).
    \label{eq:initial_sign}
\end{equation}

Thus, the sign of the initial value of $v(t)$
is determined by the relationship between the
prescribed accretion duration $T$ and the
critical value~\eqref{eq:Tcritical}.

It is noteworthy that the critical value
\eqref{eq:Tcritical} depends only on the
rheological parameters of the material and
is independent of the geometrical parameters
of the cylinder and the magnitude of the
initial pressure.

Relations~\eqref{eq:v_ode},
\eqref{eq:v_initial}--\eqref{eq:initial_sign}
provide the basis for the subsequent analytical
investigation of the spatial distribution
of radial stress.
    %%% ----------------------------------------------------------------------
\section{Localization of the radial stress minimum}

Consider the problem with instantaneous initial
loading formulated in Sections~2--4.
To determine the spatial location of the global
minimum of radial stress, we investigate the sign
of the function $v(t)$ satisfying
equation~\eqref{eq:v_ode} with the initial
condition~\eqref{eq:v_initial}.

Denote $v_0=v(0+)$.

\begin{theorem}
Let conditions~\eqref{eq:growth},
\eqref{eq:geometry}, and
\eqref{eq:relaxation}--\eqref{eq:pressure}
be satisfied, and let the initial pressure be
applied instantaneously to an initially undeformed
cylinder of zero material age.

If the accretion duration satisfies
\begin{equation}
    T\leq T_{\mathrm{cr}}
    =\frac{1}{2\gamma(C_0+A_0)},
    \label{eq:localization_condition}
\end{equation}
then, for every $0<t\leq T$, the radial stress
attains its unique global minimum at the interface
between the original and accreted materials:
\begin{equation}
    \underset{r\in[a(t),b_0]}
    {\operatorname{argmin}}\,\sigma_r(t,r)
    =\{a_0\}.
    \label{eq:global_minimum}
\end{equation}
Moreover,
\begin{equation}
    \sigma_r(t,a_0)<-P(t).
    \label{eq:stress_amplification}
\end{equation}
\end{theorem}

\begin{proof}
Introduce the function
\begin{equation}
    Q(t)=\int_0^t q(\xi)\,d\xi,
    \label{eq:integrating_function}
\end{equation}
where the coefficient $q(t)$ is defined
by~\eqref{eq:q}.

Multiplying equation~\eqref{eq:v_ode}
by the integrating factor $e^{Q(t)}$
and integrating, we obtain
\begin{equation}
    v(t)=e^{-Q(t)}
    \left(
        v_0-\frac{\gamma P_0}{2T}
        \int_0^t\frac{e^{Q(\tau)}}{g(\tau)}
        \,d\tau
    \right).
    \label{eq:v_solution}
\end{equation}

According to~\eqref{eq:v_initial}
and~\eqref{eq:localization_condition},
the initial value of the function $v(t)$
satisfies the inequality
\begin{equation}
    v_0\leq0.
    \label{eq:nonpositive_initial}
\end{equation}

Since $g(t)>0$ by~\eqref{eq:gp_bounds},
the integral in~\eqref{eq:v_solution} is strictly
positive for $t>0$.
As $\gamma P_0/(2T)>0$, the expression in parentheses
is strictly negative even in the limiting case $v_0=0$.
Consequently,
\begin{equation}
    v(t)<0,\qquad 0<t\leq T.
    \label{eq:negative_velocity}
\end{equation}

It follows from the definition of the
hereditary function~\eqref{eq:B},
the positivity of the relaxation function
\eqref{eq:kernelbounds}, and inequality
\eqref{eq:negative_velocity} that
\begin{equation}
    B(t,s)<0,\qquad 0\leq s<t\leq T.
    \label{eq:negative_B}
\end{equation}

According to the equilibrium equation
\eqref{eq:equilibrium} and relation
\eqref{eq:stress_difference}, in the
accreted material we have
\begin{equation}
    \frac{\partial\sigma_r}{\partial r}
    =\frac{2B(t,s(r))}{r^3}<0,
    \qquad a(t)<r<a_0.
    \label{eq:decreasing_stress}
\end{equation}

Thus, the radial stress is strictly decreasing
with respect to the radial coordinate in the
accreted material.

Taking into account the continuity condition
\eqref{eq:continuity}, the boundary condition
\eqref{eq:boundary}, and the positivity of
the pressure~\eqref{eq:pressure}, we obtain
\begin{equation}
    \sigma_r(t,a_0)
    <\sigma_r(t,a(t))
    =-P(t)<0.
    \label{eq:interface_inequality}
\end{equation}

On the other hand, it follows from
\eqref{eq:stress_original} and the definition
of $k_0$ in~\eqref{eq:notation} that
\begin{equation}
    \sigma_r(t,a_0)=-k_0H(t).
    \label{eq:interface_stress}
\end{equation}

Since $k_0>0$, relations
\eqref{eq:interface_inequality}
and~\eqref{eq:interface_stress} imply
\begin{equation}
    H(t)>0.
    \label{eq:positive_H}
\end{equation}

Differentiating~\eqref{eq:stress_original}
with respect to the radial coordinate
and using~\eqref{eq:positive_H}, we obtain
\begin{equation}
    \frac{\partial\sigma_r}{\partial r}
    =\frac{2H(t)}{r^3}>0,
    \qquad a_0<r<b_0.
    \label{eq:increasing_stress}
\end{equation}

Hence, the radial stress is strictly increasing
in the original material.

By virtue of the continuity condition
\eqref{eq:continuity} and the strict monotonicity
properties~\eqref{eq:decreasing_stress}
and~\eqref{eq:increasing_stress}, the point
$r=a_0$ is the unique global minimizer of
the radial stress on the interval $[a(t),b_0]$.

Inequality~\eqref{eq:stress_amplification}
follows directly from
\eqref{eq:interface_inequality}.
\end{proof}

Under the conditions of the theorem, the radial
stress is negative throughout the cylinder wall,
except at the outer surface, where it vanishes.
This follows from the boundary conditions
\eqref{eq:boundary} and the monotonicity
properties~\eqref{eq:decreasing_stress},
\eqref{eq:increasing_stress}.

Consequently, the global minimum of radial
stress corresponds to the maximum magnitude
of radial compression.

In the classical Lame problem for an elastic
hollow cylinder subjected to internal pressure
in the absence of external pressure, the maximum
radial compression occurs at the inner surface.

In contrast, in the hereditary model of internal
surface accretion considered here, condition
\eqref{eq:localization_condition} ensures that
the maximum radial compression occurs at the
interface between the original and accreted
materials. Moreover, its magnitude strictly
exceeds the applied internal pressure, as
established by~\eqref{eq:stress_amplification}.

The numerical investigations presented
in~\cite[Section~5.4]{Siasiev2022}
describe the evolution of the stress-strain
state for prescribed accretion durations.
The result established here provides an
analytical sufficient condition for the
localization of the global minimum of radial
stress throughout the accretion process,
without reconstructing the entire spatial
stress field.

Condition~\eqref{eq:localization_condition}
is sufficient. If it is violated, the theorem
does not determine the spatial location of
the radial stress minimum at an arbitrary
instant of time.
    %%% ----------------------------------------------------------------------
\section{Influence of the preloading history}

Suppose that, before the onset of accretion,
the original cylinder, initially undeformed and
having no previous loading history, is subjected
to internal pressure over the interval
$[-\delta,0]$, where $\delta>0$.
No material is attached during this interval.

The preloading pressure
$P_\delta\in AC[-\delta,0]$, where $AC$
denotes the class of absolutely continuous
functions, satisfies the conditions
\begin{equation}
    P_\delta(-\delta)=0,\qquad
    P_\delta(0)=P_0,
    \label{eq:preload_boundary}
\end{equation}
\begin{equation}
    P'_\delta(t)\geq0
    \quad\text{a.e. on }[-\delta,0].
    \label{eq:preload_monotonicity}
\end{equation}

Let $\eta\geq0$ denote the age of the original
material at the beginning of preloading.
The rheological coefficient over the preloading
interval is given by
\begin{equation}
    c_\delta(t)=C_0+
    A_0e^{-\beta(\eta+t+\delta)}.
    \label{eq:preload_aging}
\end{equation}

By virtue of~\eqref{eq:parameters},
\begin{equation}
    0<c_-\leq c_\delta(t)\leq c_+<1,
    \label{eq:preload_aging_bounds}
\end{equation}
where
\begin{equation}
    \begin{aligned}
        c_-&=C_0+A_0e^{-\beta(\eta+\delta)},\\
        c_+&=C_0+A_0e^{-\beta\eta}.
    \end{aligned}
    \label{eq:c_bounds}
\end{equation}

After the onset of accretion, the internal
pressure is prescribed by~\eqref{eq:pressure}.
The coefficient $g(t)$ retains the form
\eqref{eq:g}, whereas the coefficient $p(t)$
defined by~\eqref{eq:p} is replaced by
\begin{equation}
    \begin{aligned}
        p_\delta(t)=2G\bigg[
        &k_0(C_0+A_0e^{-\beta(\eta+\delta+t)})\\
        &+\frac{D}{T}
        \left(C_0t+
        \frac{A_0}{\beta}(1-e^{-\beta t})\right)
        \bigg].
    \end{aligned}
    \label{eq:p_preload}
\end{equation}

The age of each newly attached material layer
is measured from the instant of its attachment.

For the original material, the hereditary
function~\eqref{eq:H} is replaced by
\begin{equation}
    H_\delta(t)=
    \int_{-\delta}^{t}
    \mu(t+\eta+\delta,\tau+\eta+\delta)
    v(\tau)\,d\tau.
    \label{eq:H_preload}
\end{equation}

The function $B(t,s)$ retains the form
\eqref{eq:B}, while relations
\eqref{eq:stress_difference}
and~\eqref{eq:stress_original}--%
\eqref{eq:pressure_time}
remain valid upon replacing $H$ by $H_\delta$.

\subsection{Initial state of the hereditary system}

During the preloading stage, the geometry
of the original cylinder remains unchanged.
Let $A\in AC[-\delta,0]$, with
$A(-\delta)=0$ and $v(t)=A'(t)$ almost
everywhere.

The hereditary pressure equation takes the form
\[
    P_\delta(t)=g(0)\int_{-\delta}^{t}
    \left[1-c_\delta(\tau)
    \left(1-e^{-\gamma(t-\tau)}\right)\right]
    v(\tau)\,d\tau.
\]

Introduce the hereditary variable
\[
    M(t)=g(0)\int_{-\delta}^{t}
    c_\delta(\tau)e^{-\gamma(t-\tau)}
    v(\tau)\,d\tau.
\]

Differentiating these integral representations,
we obtain the following system almost everywhere:
\begin{equation}
    \begin{aligned}
        P'_\delta(t)&=g(0)v(t)-\gamma M(t),\\
        M'(t)&=g(0)c_\delta(t)v(t)-\gamma M(t).
    \end{aligned}
    \label{eq:preload_system}
\end{equation}
Eliminating $v(t)$ from
\eqref{eq:preload_system}, we obtain
\begin{equation}
    \begin{gathered}
        M'(t)+\gamma[1-c_\delta(t)]M(t)
        =c_\delta(t)P'_\delta(t),\\
        M(-\delta)=0.
    \end{gathered}
    \label{eq:preload_memory_ode}
\end{equation}

The solution of~\eqref{eq:preload_memory_ode}
at the onset of accretion is given by
\begin{equation}
    \begin{aligned}
        M(0)=\int_{-\delta}^{0}
        &c_\delta(\tau)P'_\delta(\tau)\\
        &\times\exp\left[
        -\gamma\int_\tau^0
        (1-c_\delta(\xi))\,d\xi
        \right]d\tau.
    \end{aligned}
    \label{eq:preload_M_initial}
\end{equation}

Integrating the first equation of
\eqref{eq:preload_system} and taking into
account~\eqref{eq:preload_boundary}
and $A(-\delta)=0$, we obtain the initial
value of the generalized displacement:
\begin{equation}
    A(0)=\frac{P_0}{g(0)}
    +\frac{\gamma}{g(0)}
    \int_{-\delta}^{0}M(\tau)\,d\tau.
    \label{eq:preload_A_initial}
\end{equation}

After the onset of accretion, the hereditary
variable and the generalized velocity satisfy
the system
\begin{equation}
    \begin{aligned}
        P'(t)&=g(t)v(t)-\gamma M(t),\\
        M'(t)&=p_\delta(t)v(t)-\gamma M(t).
    \end{aligned}
    \label{eq:postpreload_system}
\end{equation}

Indeed, the contribution of the preloading
history to the hereditary variable $M(t)$
is given by $e^{-\gamma t}M(0)$, whereas
the contribution of subsequent loading is
determined by the convolution
\[
    \int_0^t p_\delta(\tau)
    e^{-\gamma(t-\tau)}v(\tau)\,d\tau.
\]

Consequently, system~\eqref{eq:postpreload_system}
leads to equation~\eqref{eq:v_ode},
with $p$ replaced by $p_\delta$
in~\eqref{eq:q}.

Taking into account the pressure law
\eqref{eq:pressure}, the initial value
of the generalized velocity is given by
\begin{equation}
    v(0+)=\frac{P_0}{g(0)}
    \left[
        \gamma\frac{M(0)}{P_0}
        -\frac{1}{2T}
    \right].
    \label{eq:preload_v_initial}
\end{equation}

Define the critical accretion duration
corresponding to a prescribed preloading history:
\begin{equation}
    T_{\mathrm{cr}}^{(\delta)}
    =\frac{P_0}{2\gamma M(0)}.
    \label{eq:preload_Tcritical}
\end{equation}

The positivity of $M(0)$ follows from
conditions~\eqref{eq:preload_boundary},
\eqref{eq:preload_monotonicity},
\eqref{eq:preload_aging_bounds},
and representation~\eqref{eq:preload_M_initial}.

\subsection{Sharp bounds on the critical accretion duration}

Introduce the weight function
\begin{equation}
    w(\tau)=c_\delta(\tau)
    \exp\left[
        -\gamma\int_\tau^0
        (1-c_\delta(\xi))\,d\xi
    \right]
    \label{eq:weight_function}
\end{equation}
and denote
\begin{equation}
    w_{\min}=\min_{\tau\in[-\delta,0]}w(\tau),
    \qquad
    w_{\max}=\max_{\tau\in[-\delta,0]}w(\tau).
    \label{eq:weight_extrema}
\end{equation}

\begin{theorem}
For every preloading history satisfying
conditions~\eqref{eq:preload_boundary}
and~\eqref{eq:preload_monotonicity},
the critical accretion duration satisfies
the two-sided estimate
\begin{equation}
    \frac{1}{2\gamma w_{\max}}
    \leq T_{\mathrm{cr}}^{(\delta)}
    \leq\frac{1}{2\gamma w_{\min}}.
    \label{eq:sharp_bounds}
\end{equation}

The bounds in~\eqref{eq:sharp_bounds}
are sharp in the sense of the infimum and
supremum over the considered class of
absolutely continuous monotone
preloading histories.
\end{theorem}

\begin{proof}
It follows from~\eqref{eq:preload_M_initial}
and~\eqref{eq:weight_function} that
\begin{equation}
    \frac{M(0)}{P_0}
    =\int_{-\delta}^{0}
    w(\tau)\frac{P'_\delta(\tau)}{P_0}\,d\tau.
    \label{eq:weighted_average}
\end{equation}

According to conditions
\eqref{eq:preload_boundary}
and~\eqref{eq:preload_monotonicity},
\begin{equation}
    \begin{gathered}
        \frac{P'_\delta(\tau)}{P_0}\geq0
        \quad\text{a.e.},\\
        \int_{-\delta}^{0}
        \frac{P'_\delta(\tau)}{P_0}\,d\tau=1.
    \end{gathered}
    \label{eq:normalized_derivative}
\end{equation}

Multiplying the inequalities
$w_{\min}\leq w(\tau)\leq w_{\max}$
by the nonnegative function appearing
in~\eqref{eq:normalized_derivative}
and integrating, we obtain
\begin{equation}
    0<w_{\min}
    \leq\frac{M(0)}{P_0}
    \leq w_{\max}.
    \label{eq:memory_bounds}
\end{equation}

Substitution of~\eqref{eq:memory_bounds}
into~\eqref{eq:preload_Tcritical}
yields~\eqref{eq:sharp_bounds}.

To establish the sharpness of the bounds,
let $\tau_*$ be a point at which the
continuous function $w$ attains its maximum.
For $\varepsilon>0$, define the interval
\begin{equation}
    I_\varepsilon=[-\delta,0]
    \cap[\tau_*-\varepsilon,\tau_*+\varepsilon].
    \label{eq:concentration_interval}
\end{equation}

Consider preloading histories with
$P_{\delta,\varepsilon}(-\delta)=0$
and derivatives
\begin{equation}
    P'_{\delta,\varepsilon}(\tau)
    =\frac{P_0}{|I_\varepsilon|}
    \mathbf{1}_{I_\varepsilon}(\tau),
    \label{eq:concentrated_loading}
\end{equation}
where $\mathbf{1}_{I_\varepsilon}$ denotes
the indicator function of $I_\varepsilon$
and $|I_\varepsilon|$ is its length.

These preloading histories satisfy
conditions~\eqref{eq:preload_boundary}
and~\eqref{eq:preload_monotonicity}.

By continuity of the function $w$,
we have
\begin{equation}
    \begin{aligned}
        \lim_{\varepsilon\to0+}
        \frac{M_\varepsilon(0)}{P_0}
        &=
        \lim_{\varepsilon\to0+}
        \frac{1}{|I_\varepsilon|}
        \int_{I_\varepsilon}w(\tau)\,d\tau\\
        &=w_{\max}.
    \end{aligned}
    \label{eq:sharpness_limit}
\end{equation}

Consequently, the lower bound
in~\eqref{eq:sharp_bounds} is the infimum
of the critical accretion duration over
the admissible class of preloading histories.

An analogous construction at a point
where $w$ attains its minimum establishes
that the upper bound is the supremum.
\end{proof}

\subsection{Mechanical consequences}

Relations~\eqref{eq:preload_aging_bounds}
and~\eqref{eq:weight_function} imply
\begin{equation}
    c_-e^{-\gamma(1-c_-)\delta}
    \leq w(\tau)\leq c_+.
    \label{eq:explicit_weight_bounds}
\end{equation}

Introduce the sharp bounds
\begin{equation}
    T_-^*=\frac{1}{2\gamma w_{\max}},
    \qquad
    T_+^*=\frac{1}{2\gamma w_{\min}},
    \label{eq:exact_T_bounds}
\end{equation}
and the explicit bounds
\begin{equation}
    T_-=\frac{1}{2\gamma c_+},
    \qquad
    T_+=\frac{e^{\gamma(1-c_-)\delta}}
    {2\gamma c_-}.
    \label{eq:explicit_T_bounds}
\end{equation}

According to~\eqref{eq:sharp_bounds}
and~\eqref{eq:explicit_weight_bounds},
\begin{equation}
    T_-\leq T_-^*
    \leq T_{\mathrm{cr}}^{(\delta)}
    \leq T_+^*\leq T_+.
    \label{eq:T_bounds_chain}
\end{equation}

If $T\leq T_{\mathrm{cr}}^{(\delta)}$,
relations~\eqref{eq:preload_v_initial}
and~\eqref{eq:preload_Tcritical}
imply that $v(0+)\leq0$.

Representation~\eqref{eq:v_solution}
remains valid with the coefficient $q$
corresponding to~\eqref{eq:p_preload}.
Consequently, $v(t)<0$ for $0<t\leq T$.

The proof of the localization theorem
established in Section~5 remains applicable,
with $H$ replaced by $H_\delta$,
since the sign arguments
\eqref{eq:negative_B}--%
\eqref{eq:increasing_stress}
remain unchanged.

Since $T_-^*\leq T_{\mathrm{cr}}^{(\delta)}$
by~\eqref{eq:T_bounds_chain}, we obtain,
for every admissible preloading history,
\begin{equation}
    \begin{gathered}
        T\leq T_-^*
        \quad\Longrightarrow\quad
        \underset{r\in[a(t),b_0]}
        {\operatorname{argmin}}\,\sigma_r(t,r)
        =\{a_0\},\\
        0<t\leq T.
    \end{gathered}
    \label{eq:uniform_localization}
\end{equation}

A simpler sufficient condition is
$T\leq T_-$.

If $T>T_+^*$, the initial generalized
velocity is positive for every admissible
preloading history. This does not exclude
subsequent migration of the radial stress
minimum towards the material interface.

For intermediate values of the accretion
duration, the explicit bounds
\eqref{eq:explicit_T_bounds} alone do not
determine the localization regime.

The sharpness of~\eqref{eq:sharp_bounds}
refers to a mathematical class of loading
histories without an upper restriction on
the rate of pressure variation. It does not
imply the technological attainability
of the limiting loading regimes.

Unlike an analysis based on a prescribed
pressure function, the estimates obtained
here characterize the entire admissible
class of preloading histories through
the extrema of the weight function
\eqref{eq:weight_function}.

\subsection{Limiting transition}

For fixed $\eta\geq0$, relations
\eqref{eq:c_bounds}
and~\eqref{eq:T_bounds_chain} imply,
uniformly over the admissible preloading
histories, that
\begin{equation}
    \lim_{\delta\to0+}
    T_{\mathrm{cr}}^{(\delta)}
    =\frac{1}{2\gamma
    (C_0+A_0e^{-\beta\eta})}.
    \label{eq:preload_limit}
\end{equation}

In particular, for $\eta=0$,
we recover the critical accretion duration
\eqref{eq:Tcritical} corresponding to
instantaneous initial loading:
\begin{equation}
    \lim_{\delta\to0+}
    T_{\mathrm{cr}}^{(\delta)}
    =T_{\mathrm{cr}}.
    \label{eq:instantaneous_limit}
\end{equation}

Thus, the instantaneous loading model
considered in Sections~2--5 is recovered,
with respect to the critical accretion
duration, as the limiting case of the
finite-duration preloading model.
    %%% ----------------------------------------------------------------------
\section{Numerical investigation}

\subsection{Model parameters and computational procedure}

The numerical investigation is carried out
for the problem with instantaneous initial
loading considered in Sections~2--5.

The rheological and geometrical parameters
are adopted from~\cite[Section~5.4,
p.~90]{Siasiev2022}:
\begin{equation}
    \begin{gathered}
        C_0=0.38,\qquad A_0=0.55,\\
        \beta=0.015\,\mathrm{h}^{-1},
        \qquad
        \gamma=0.1\,\mathrm{h}^{-1}.
    \end{gathered}
    \label{eq:numerical_rheology}
\end{equation}
\begin{equation}
    \frac{a_0}{b_0}=0.9,\qquad
    \frac{a_1}{b_0}=0.5.
    \label{eq:numerical_geometry}
\end{equation}

The radial coordinate is normalized by
the outer radius $b_0$, and stresses are
normalized by the initial pressure $P_0$.
Unit values of $b_0$, $P_0$, and $G$
are used in the computations.

This normalization exploits the linearity
of the governing model and does not prescribe
a physical ratio of the applied pressure
to the shear modulus. The applicability
of the small-strain approximation to a
particular technological process requires
a separate assessment.

According to~\eqref{eq:Tcritical},
the critical accretion duration is
\begin{equation}
    T_{\mathrm{cr}}
    =\frac{1}{2\cdot0.1\cdot(0.38+0.55)}
    \approx5.376344\,\mathrm{h}.
    \label{eq:numerical_Tcritical}
\end{equation}

For the numerical evaluation of the
hereditary functions, we use the system
following from
\eqref{eq:pressure_derivative}
and~\eqref{eq:M_derivative}:
\begin{equation}
    \begin{aligned}
        v(t)&=\frac{P'(t)+\gamma M(t)}{g(t)},\\
        M'(t)&=p(t)v(t)-\gamma M(t).
    \end{aligned}
    \label{eq:numerical_system}
\end{equation}

The initial conditions are determined
by~\eqref{eq:initial_A}
and~\eqref{eq:M_initial}.

The system for $A(t)$ and $M(t)$
is integrated using the adaptive
Runge--Kutta method RK45 implemented
in the SciPy \texttt{solve\_ivp} solver.
The relative and absolute tolerances
are $10^{-11}$ and $10^{-13}$,
respectively.

The hereditary integrals
\eqref{eq:H} and~\eqref{eq:B}
are evaluated using a 64-point
Gauss--Legendre quadrature.

The spatial integral in
\eqref{eq:stress_accreted}
is evaluated using the composite
trapezoidal rule on a grid generated
by uniformly discretizing the
attachment time $s$ and transforming
the resulting nodes into radial
coordinates according to
\eqref{eq:attachment}.

To characterize the intensity of
radial compression, we introduce
the dimensionless coefficient
\begin{equation}
    K(t)=
    \frac{-\displaystyle\min_{r\in[a(t),b_0]}
    \sigma_r(t,r)}{P(t)}.
    \label{eq:compression_factor}
\end{equation}

By virtue of the boundary condition
\eqref{eq:boundary}, $K(t)\geq1$.
The inequality $K(t)>1$ indicates
that the maximum radial compression
exceeds the applied internal pressure.

For all the accretion durations
considered below, the computed value
of $H(T)$ is positive.
Consequently, according to
\eqref{eq:stress_original},
the minimum radial stress in the
original material is attained at
$r=a_0$.

Since this point is included in the
computational grid, the global minimum
at the final instant can be approximated
by searching over the grid nodes of
the accreted region, including its
endpoints.

\subsection{Numerical results}

Table~\ref{tab:compression_results}
presents the values of the compression
coefficient~\eqref{eq:compression_factor}
and the corresponding radial coordinates
of the computed minimum at the completion
of accretion.

The results are obtained using a spatial
grid with 6400 intervals.

\begin{table}[htbp]
    \centering
    \caption{Maximum radial compression
    at the completion of accretion}
    \label{tab:compression_results}
    \begin{tabular}{cccc}
        \hline
        $T$, h & $K(T)$ &
        $(K(T)-1)\cdot100$, \% &
        $r_{\min}/b_0$\\
        \hline
        2       & 1.53152816 & 53.1528 & 0.900000\\
        5       & 1.23008656 & 23.0087 & 0.900000\\
        $T_{\mathrm{cr}}$
                & 1.19780440 & 19.7804 & 0.900000\\
        10      & 1.00294707 & 0.2947  & 0.570277\\
        50      & 1.00000000 & 0       & 0.500000\\
        \hline
    \end{tabular}
\end{table}

For the first three accretion durations,
the numerical results agree with the
analytical localization criterion
\eqref{eq:localization_condition}:
the minimum radial stress is attained
at the interface between the original
and accreted materials.

For $T=10\,\mathrm{h}$, the computed
minimum is located within the accreted
material, whereas for
$T=50\,\mathrm{h}$ it is attained
at the inner surface of the cylinder.

These two results refer to the final
instant of accretion and do not
establish the position of the minimum
throughout the entire process.

\begin{figure}[htbp]
    \centering
    \includegraphics[width=0.95\textwidth]{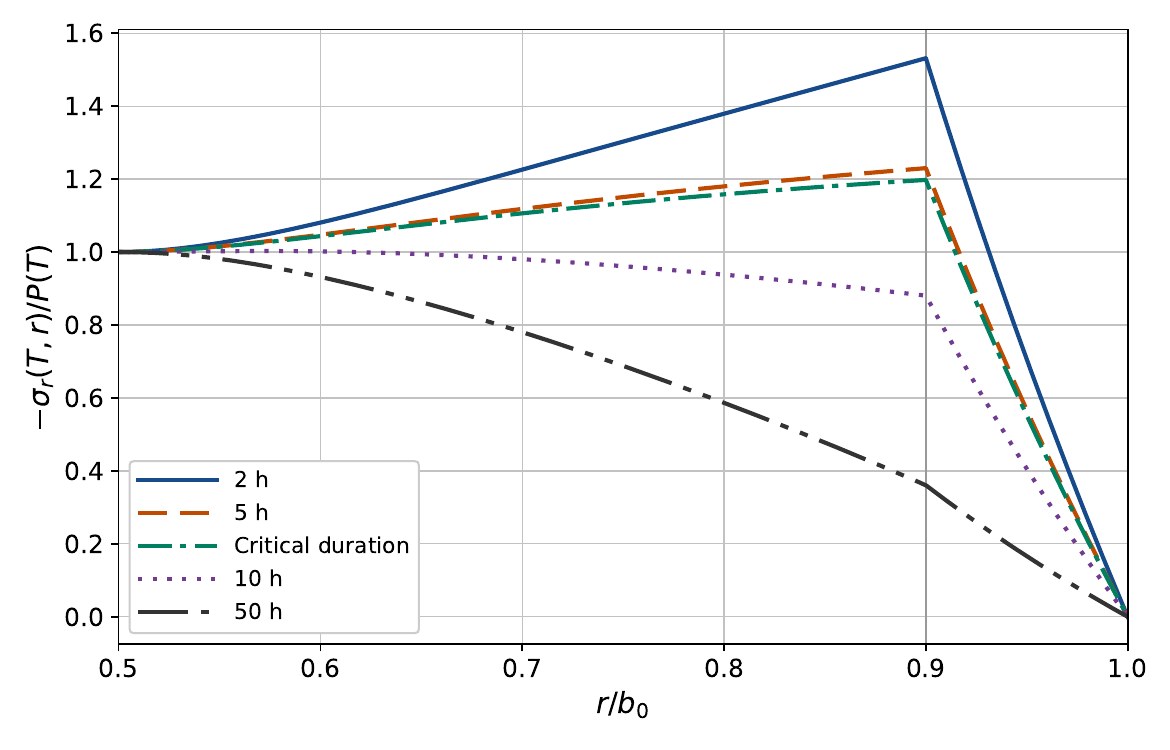}
    \caption{Normalized radial stress
    distributions at the completion
    of accretion for different
    accretion durations.
    The vertical line indicates
    the interface between the original
    and accreted materials.}
    \label{fig:radial_stress_profiles}
\end{figure}

Figure~\ref{fig:radial_stress_profiles}
illustrates the spatial distributions
of radial stress at the completion
of accretion for the considered
values of $T$.

The numerical results illustrate
three possible localization regimes:
the material interface, the interior
of the accreted region, and the inner
surface of the cylinder.

The first regime is established
analytically under condition
\eqref{eq:localization_condition},
whereas the other two regimes are
illustrated by the computed examples.

\subsection{Numerical convergence}

To assess the sensitivity of the
computed results to spatial
discretization, calculations are
performed on grids containing
400, 1600, and 6400 intervals.

The corresponding values of the
compression coefficient are presented
in Table~\ref{tab:convergence}.

\begin{table}[htbp]
    \centering
    \caption{Convergence of the computed
    compression coefficient $K(T)$}
    \label{tab:convergence}
    \begin{tabular}{cccc}
        \hline
        $T$, h &
        $N=400$ &
        $N=1600$ &
        $N=6400$\\
        \hline
        2  & 1.53152773 & 1.53152813 & 1.53152816\\
        5  & 1.23008609 & 1.23008653 & 1.23008656\\
        $T_{\mathrm{cr}}$
           & 1.19780395 & 1.19780438 & 1.19780440\\
        10 & 1.00294690 & 1.00294706 & 1.00294707\\
        50 & 1.00000000 & 1.00000000 & 1.00000000\\
        \hline
    \end{tabular}
\end{table}

An additional consistency check is
provided by the residual of the
radial stress continuity condition
\eqref{eq:continuity}:
\begin{equation}
    \varepsilon(T)=
    \frac{
    |\sigma_r(T,a_0-0)+k_0H(T)|
    }{P_0}.
    \label{eq:continuity_residual}
\end{equation}

Here $\sigma_r(T,a_0-0)$ is evaluated
using the numerical integration of
\eqref{eq:stress_accreted},
whereas $H(T)$ is computed independently
of the spatial quadrature using
\eqref{eq:H}.

For the grid with 6400 intervals,
the maximum value of the residual
\eqref{eq:continuity_residual}
over the five considered accretion
durations is approximately
$9.04\cdot10^{-10}$.

The maximum absolute change in the
computed compression coefficient
when increasing the number of
intervals from 1600 to 6400 is
less than $2.8\cdot10^{-8}$.

These quantities characterize the
observed numerical convergence and
consistency of the stress
reconstruction procedure.
They do not constitute rigorous
a priori error estimates.

\subsection{Discussion of the numerical results}

The computed stress distributions
illustrate the mechanical significance
of the analytical result established
in Section~5.

For sufficiently short accretion
durations, the maximum radial
compression occurs not at the
loaded inner surface but at the
interface between the original
and accreted materials.

In particular, for
$T=2\,\mathrm{h}$, the magnitude
of the maximum radial compression
exceeds the applied pressure
at the final instant by
approximately $53\%$.

For the considered examples,
increasing the accretion duration
is accompanied by a reduction
in the compression coefficient
and a change in the spatial
location of the computed minimum.

From a physical viewpoint, longer accretion durations
allow previously deposited material to undergo more
pronounced viscoelastic relaxation while the applied
internal pressure gradually decreases.
The combined effect of these mechanisms may reduce
the concentration of radial compression at the material
interface and favor the localization of the stress
minimum closer to the loaded inner surface.

However, these numerical results
do not establish the monotonicity
of $K(T)$ with respect to the
accretion duration over the
entire admissible parameter range.

From a mechanical viewpoint,
the results demonstrate that
the applied internal pressure
alone may underestimate the
maximum radial compression
within the cylinder wall.

The numerical investigation
is restricted to instantaneous
initial loading and therefore
does not constitute a numerical
verification of the sharp bounds
established in Section~6 for
arbitrary admissible preloading
histories.

The computations provide a
numerical illustration of the
analytical localization criterion
and the possible stress
localization regimes beyond its
range of applicability.
They should not be interpreted
as independent experimental
validation of the hereditary
model.
    %%% ----------------------------------------------------------------------   
\section{Conclusions}

The problem of radial stress localization
in a viscoelastic hollow cylinder undergoing
internal surface accretion has been investigated
within a linear hereditary model with
a moving boundary.

The principal results of the study are
as follows.

\begin{enumerate}

\item
For the considered relaxation function
and prescribed accretion law, the governing
Volterra integral equation has been reduced
to an equivalent second-order ordinary
differential equation.
The initial conditions accounting for
instantaneous initial loading have been
established, and the existence and
uniqueness of the solution have been
justified.

\item
An analytical sufficient condition for
the localization of the unique global
minimum of radial stress at the interface
between the original and accreted materials
has been established.
The corresponding critical accretion
duration depends only on the rheological
parameters and is independent of the
geometrical dimensions of the cylinder
and the initial pressure.
Under this condition, the maximum radial
compression strictly exceeds the applied
internal pressure throughout the
accretion process.

\item
The influence of finite-duration
preloading on the initial hereditary
state has been investigated.
Sharp two-sided bounds on the critical
accretion duration have been obtained
over the class of absolutely continuous
monotone preloading histories.
Explicit estimates depending on the
material age, rheological parameters,
and preloading duration have also
been established.

\item
The critical accretion duration for
instantaneous initial loading has been
recovered as the limiting case of
finite-duration preloading with
zero initial material age.
The convergence is uniform over the
admissible class of preloading histories.

\item
The numerical investigation has
illustrated three spatial localization
regimes of the radial stress minimum:
at the material interface, within the
accreted material, and at the inner
surface of the cylinder.
For the considered short-duration
accretion regime, the maximum radial
compression at the completion of
accretion exceeds the applied pressure
by approximately $53\%$.

\end{enumerate}

The obtained results provide an analytical
basis for identifying potentially critical
regions of radial compression in growing
viscoelastic cylindrical bodies without
requiring a complete reconstruction of
the spatial stress field.

The conclusions are restricted to the
considered constitutive assumptions,
accretion law, and loading conditions.
Further investigations may address
more general relaxation functions,
nonmonotone loading histories, and
the influence of finite deformations
on stress localization.

    %%% ----------------------------------------------------------------------   

    %%% ----------------------------------------------------------------------

\end{document}